\documentclass[11pt]{article}

\usepackage[margin=0.95in]{geometry}
\usepackage{amsmath,amssymb,amsthm,mathtools}
\usepackage{booktabs,longtable,graphicx}
\usepackage{microtype}
\usepackage[authoryear,round]{natbib}
\usepackage[colorlinks=true,linkcolor=blue,citecolor=blue,urlcolor=blue]{hyperref}
\usepackage[capitalize,nameinlink,noabbrev]{cleveref}
\usepackage[section]{placeins}

\theoremstyle{remark}

\newcommand{\E}{\mathbb{E}}

\hypersetup{
  pdftitle={Price Correction Across Market States: Evidence from Uniswap v3 Pools},
  pdfauthor={Wen-Ting Wang},
  pdfsubject={Market microstructure; automated market makers; price adjustment; decentralized finance},
  pdfkeywords={Market microstructure, Automated market makers, Price adjustment, Cryptocurrency markets, Execution incidence}
}

\title{Price Correction Across Market States:\\
Evidence from Uniswap v3 Pools}
\author{Wen-Ting Wang\\
{\small Institute of Statistics, National Chung Hsing University, Taichung, Taiwan}\\
{\small Email: \texttt{egpivo@gmail.com}}}
\date{}

\begin{document}
\maketitle

\begin{abstract}
Does observed price-correction behavior carry across market states and sample windows? Aggregate adjustment can conceal changes in the states a market visits and in its response to those states. We study Uniswap v3 pools in which native-price revision is execution-mediated, using a 57-day high-frequency panel and a strict-prior, two-venue external reference. Same-block measurement separates execution incidence from conditional correction magnitude in two matched 5 basis point (bp) Uniswap v3 pools on Ethereum and Base. A simple fee-normalized directional prediction, frozen before confirmation outcomes were inspected, yields slope changes of the opposite sign in both primary markets. Response-map transport and support-cap robustness, designed after this failure, are post-confirmatory exploratory analyses. Raw means conceal positive state-composition and negative conditional-magnitude contributions across non-overlapping windows. This offsetting pattern persists after excluding the open-ended high-discrepancy bin, but is not established where the fee-normalized discrepancy is at most two; full support substantially amplifies the differences. The findings describe sample-specific price-adjustment heterogeneity, without causal or structural interpretation or a universal transport claim.
\end{abstract}

\noindent\textbf{Keywords:} Market microstructure; Automated market makers; Price adjustment; Cryptocurrency markets; Execution incidence.\\
\textbf{JEL classification:} G14; C58.

\section{Introduction}

Observed price adjustment can change because markets visit different states,
because execution becomes more or less frequent in those states, or because
the price response conditional on execution changes. An aggregate average
cannot distinguish these margins. Similar average correction may therefore
conceal offsetting changes in state composition and conditional response.
The empirical question is whether a measured price-correction map carries
across non-overlapping market windows, and how that assessment depends on
the range of price discrepancies observed.

Automated market makers (AMMs) provide a transparent laboratory for this
question. In the Uniswap v3 pools studied here, native-price revision requires
a reserve-changing swap. Holding the external reference fixed within a
block, a block without a focal-pool swap has exactly zero native-price
correction. Execution incidence and correction conditional on execution can
thus be observed separately. A central limit order book can instead revise
quotes without execution. This measurement property belongs to the passive
pools studied here rather than to onchain market making in general: actively
managed venues may revise pricing state separately from a user trade. The
institutional distinction motivates our measurement; it does not make these
pools representative of all financial markets.

We study two matched 5\,bp ETH--USDC pools on Ethereum and Base using a
57-day high-frequency panel and a strict-prior reference from two external
venues. The central finding is that slightly higher aggregate correction in
the earlier confirmation window conceals positive state-composition and
negative conditional-magnitude contributions in both pools. The pattern
survives removal of the open-ended high-discrepancy bin, but is not
established over the narrower range in which discrepancies are at most
twice the log-fee equivalent. Full support substantially amplifies the
differences. This is evidence about the observed windows, not a new
econometric concept or a general law of price adjustment.

\paragraph{Measurement.}
We construct external-reference correction at block frequency and separate
focal-pool swap incidence from signed correction magnitude conditional on a
swap. The accounting algebra is elementary: the non-execution zero branch
makes the product of these two margins equal to mean correction at a given
discrepancy. The contribution is its empirical implementation with a
strict-prior reference and consistent pre- and post-block prices.

\paragraph{Independent empirical stress test.}
A deliberately simple fee-normalized response summary, frozen after
discovery but before confirmation outcomes were inspected, fails
directionally in both primary markets. The estimated slope change is
negative rather than the predicted positive value. This is evidence against
treating that global reduced-form curve as stable across the studied
windows. Subsequent support diagnostics qualify the global summary without
reversing the failed directional test.

\paragraph{Transport diagnosis.}
Response-map transport (RMT) and its support-cap robustness were designed
after the confirmation failure and are post-confirmatory exploratory.
They show how positive composition and negative conditional-magnitude
contributions offset in aggregate means. A symmetric Shapley allocation
summarizes state composition, execution incidence, and conditional magnitude;
it is an exact allocation device, not a new identification method.
Removing the open-ended bin preserves the qualitative pattern in both
primary pools; the pattern is not established on \(x\leq2\), where \(x\)
denotes the fee-normalized discrepancy defined below. These allocations
concern mean correction, not the hinge coefficient or its sign reversal.

The measurement question connects to established empirical microstructure.
\citet{hasbrouck1991information} studies interactions between trades and
quote revisions; \citet{amihud2002illiquidity} measures illiquidity through
the price response associated with trading volume.
\citet{foucault2017toxic} examine arbitrage and liquidity, including the
distinction between an execution and cancellation of a stale quote.
These studies motivate separating observed trading from the associated
price response. Our same-block correction is neither a permanent price
impact estimate nor a measure of trading surplus.

Cryptocurrency evidence provides closer comparisons.
\citet{makarov2020trading} study cross-exchange price differences and
arbitrage. \citet{brauneis2022fees} study how a maker/taker fee
change affects liquidity and trading activity, while
\citet{brauneis2022unchained} study exchange liquidity and its determinants.
\citet{easley2026microstructure} link cryptocurrency microstructure
measures to price dynamics. Price-discovery research also asks which market
incorporates information, including the study by \citet{shen2025leadership}
of information leadership. Our object complements these spreads, liquidity,
and information-leadership measures: it records how correction toward a
specified external reference separates into execution incidence and
conditional magnitude, then compares those maps across windows.
It does not estimate a market's share of efficient-price discovery.

Finance research already studies these venues as market institutions.
\citet{lehar2025decentralized} characterize liquidity-pool equilibrium and
compare an automated market maker with a centralized limit order book using
the full record of Uniswap interactions, and \citet{capponi2025liquidity}
study liquidity provision on decentralized exchanges and the division of
arbitrage rents. Neither studies the object measured here: our margin is
how correction toward a specified external reference separates into
execution incidence and conditional magnitude, and whether that map carries
across windows, rather than venue dominance or liquidity-provider returns.
The AMM literature also supplies theoretical
background. \citet{milionis2023automated} study arbitrage with fees;
\citet{najnudel2024arbitrage} study arbitrage-driven price dynamics;
\citet{li2026arbitrage} provide a calibration framework for correction
strength; and \citet{aoyagi2025coexisting} study coexistence with limit
order books. The present contribution is the measured heterogeneity and
offsetting composition and response changes. Observed swap incidence and
conditional correction are not estimates of latent arbitrage arrivals or
structural correction parameters. The sample remains two primary pools
over short windows, with BASE1 secondary and longer AMM-native histories
serving only as context.

\section{Institutional Setting, Measurement, and Data}
\label{sec:setting}

For a focal pool and block \(t\), let \(P_t^{pre}\) and \(P_t^{post}\) be the pool's native marginal price immediately before and after the block.  Let \(X_t^*\) be the strict-prior external reference.  The pre-state absolute discrepancy is
\[
 d_t^{pre}=|\log X_t^*-\log P_t^{pre}|,
 \qquad \gamma_f=-\log(1-\phi),
 \qquad x_t=d_t^{pre}/\gamma_f,
\]
where \(\phi\) is the nominal pool fee rate and \(\gamma_f\) is its log-fee
equivalent.  The same-block signed correction is
\[
 C_t=d_t^{pre}-|\log X_t^*-\log P_t^{post}|.
\]
Positive values indicate movement toward the reference; negative values indicate movement away.  Let \(S_t=1\) if the focal pool has at least one swap in the block.

\begin{figure}[t]
\centering
\includegraphics[width=\linewidth]{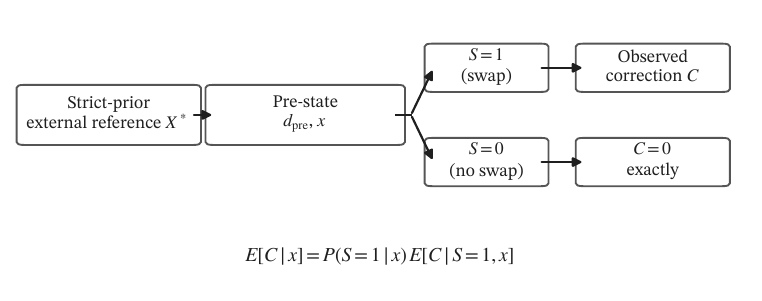}
\caption{Measurement timing and exact decomposition.  The non-swap branch has \(C=0\) by the native-price update rule; the displayed equality is therefore an accounting identity for this outcome.}
\label{fig:measurement}
\end{figure}

Under the same-block native-price outcome construction,
\[
 C_t=0\quad\text{when }S_t=0,
\]
since a block without a focal-pool swap leaves the pool's native price unchanged.  This is an accounting consequence of the outcome definition, not a claim about the Uniswap v3 protocol mechanics beyond that update rule.  Thus, for each discrepancy value or fixed bin,
\[
 \E[C\mid x]=P(S=1\mid x)\E[C\mid S=1,x].
\]
The first factor is exactly the observed probability of a focal-pool swap, not \(P(\text{corrective}\mid x)\).  The second factor is exactly the observed conditional mean correction among swap blocks.  Figure~\ref{fig:measurement} records the timing and Table~\ref{tab:decomposition} reports both terms alongside their product.

\subsection{Sample and Reference Construction}
\label{sec:data}

The high-frequency sample runs from 9 June through 5 August 2026.  It includes the 5\,bp Uniswap v3 ETH--USDC pool on Ethereum (ETH5), and 5\,bp (BASE5) and 1\,bp (BASE1) Uniswap v3 ETH--USDC pools on Base.  All three pools are confirmed Uniswap v3 by direct on-chain verification of their factory and protocol fee/tick-spacing settings.  The primary empirical comparison is ETH5 versus BASE5; BASE1 is reported as a secondary market because its later contextual classification is mixed.  Table~\ref{tab:sample-architecture} separates the correction sample from the longer historical context panel.

The primary strict-prior reference uses Bybit ETHUSDC and OKX ETH--USDC direct-USDC best bid and offer (BBO) quotes.  For each block it takes the last quote strictly before the block timestamp from each venue, requires both quotes to be no more than three seconds old, and uses the equal-weight average of their log midpoints.  There is no one-venue fallback.  This makes the reference a direct, exchange-time construction rather than a proxy stabilized by a USDT basis estimate.

Alternative USD and stablecoin-basis proxies are evaluated against this primary reference in Supplementary Appendix~\ref{app:reference}; neither is used to extend the correction sample.  The primary reference retains 377,250 blocks for ETH5 and 2,302,099 for each Base pool. Prices are reconstructed deterministically from on-chain events, with pre- and post-state prices aligned to the same block.

\label{sec:history}
The reference-based evidence covers 57 represented days. A separate historical panel places this window in each pool's own distribution of AMM-native activity, liquidity, and volatility. ETH5 and BASE5 are broadly typical on all six substantive metrics; BASE1 is mixed, with Mint/Burn activity at its 98.3rd percentile. Supplementary Appendix~\ref{app:history} retains the full definitions, table, and figure. These histories contain no external reference and cannot extend the price-correction or transport evidence.

\begin{table}[!t]\centering\scriptsize
\caption{Sample construction and historical coverage}\label{tab:sample-architecture}
\begin{tabular}{llrrlrrl}\toprule
Pool & Chain & Fee & Candidate blocks & Reference window & Retained & Retention & \shortstack{Historical\\daily-context span} \\ \midrule
ETH5 & Ethereum & 5 bp & 393,305 & 09 Jun--05 Aug 2026 & 377,250 & 95.9\% & 2021-05-06--2026-08-05 \\
BASE5 & Base & 5 bp & 2,393,726 & 09 Jun--05 Aug 2026 & 2,302,099 & 96.2\% & 2023-09-07--2026-08-06 \\
BASE1 & Base & 1 bp & 2,393,726 & 09 Jun--05 Aug 2026 & 2,302,099 & 96.2\% & 2023-09-17--2026-08-06 \\
\bottomrule\end{tabular}
\parbox{0.95\linewidth}{\footnotesize Notes: $x=d^{pre}/\gamma_f$, where $\gamma_f=-\log(1-\phi)$ and $\phi$ is the nominal pool fee rate. Same-block correction $C$ is defined only in the 57-day reference window, using the two-venue direct-USDC reference. The final column is the daily series (first full UTC day), distinct from the earlier raw/reconstructed AMM history, and contains neither $x$ nor $C$. Pool addresses are reported in Appendix~\ref{app:reconstruction}.}
\end{table}

\section{Execution and Correction Across Markets}
\label{sec:margins}

The discovery period is 6 July--5 August 2026.  It is exploratory, and its role is to describe the observed decomposition rather than to establish a transportable fee law.  Table~\ref{tab:decomposition} gives a compact all-bin summary for the primary 5\,bp pools in both the non-overlapping discovery and confirmation windows; the response maps in Figure~\ref{fig:rmt} below, together with
Supplementary Figures~\ref{fig:incidence}--\ref{fig:intensity} and
Supplementary Table~\ref{tab:decomposition-full}, retain every fixed bin.

For ETH5, observed swap incidence rises sharply across the central bins and remains high in the upper bins.  Conditional correction among swap blocks also rises across the discovery support.  For BASE5, the two margins are again distinct: incidence is lower at small discrepancies and conditional correction increases through the middle of the support.  These are descriptions of realized blocks.  They do not say that an arbitrary opportunity must produce a swap, nor that the observed conditional mean is a structural correction coefficient.

\subsection{Matched-Fee and Cross-Fee Comparisons}
\label{sec:cross-market}

Cross-market comparison has two distinct axes.  The first compares ETH5 and
BASE5, both confirmed Uniswap v3 pools (\cref{sec:setting}) at the matched
5\,bp fee tier, differing by chain.  This is a matched-protocol,
matched-fee cross-chain comparison -- a relatively clean descriptive
pairing -- but matching protocol and fee tier improves institutional
comparability without identifying a chain effect or any other causal
contrast.  Both pools show increasing
observed swap incidence through the central discrepancy range and increasing
conditional correction in the discovery bins, but their levels and
large-support behavior differ.  The 5\,bp comparison is therefore evidence
of related but non-identical realized margin behavior, not of a pooled
response law or a replication proving transportability.

The second axis compares BASE5 and BASE1 within Base across fee tiers.  BASE1
is reported in the data and confirmation tables, but it is not used to assert
matched-fee transport: its historical high-frequency window is classified as
a mixed regime, including unusually high Mint/Burn activity.  Keeping these
axes separate prevents a same-chain fee-tier comparison from being presented
as an across-chain replication.

Table~\ref{tab:decomposition} is the cross-market margin comparison: it
reports incidence, conditional correction, and aggregate correction for both
primary markets in the discovery and confirmation windows.  Table~\ref{tab:confirmation}
then reports the frozen full-support test for all three pools with BASE1
explicitly secondary.  Same-block correction compares event delivery rather
than equal wall-clock time: Ethereum and Base blocks have different typical
durations.  Supplementary Appendix~\ref{app:12s} retains the distinct 12-second tracking object for
readers who require a fixed-time comparison, but its decomposition is not
exact.

\section{Frozen Confirmation and Support Dependence}
\label{sec:confirmation}

After the exploratory discovery analysis, and before inspecting outcomes in
the held-out confirmation window, we pre-specified and froze a same-block,
swap-only conditional-correction regression:
\[
 C=\beta_0+\beta_1x+\beta_2(x-1)_+ +\varepsilon.
\]
The breakpoint is fixed at \(x=1\); there is no breakpoint search.  The
fee-normalized coordinate \(x\) provides a common empirical scale across
pools with different fee tiers; \(x=1\) is a deliberately simple,
pre-specified empirical summary subjected to independent confirmation
here, not a threshold that an existing verified theoretical source
establishes as structurally predicted.  The
frozen expected sign was \(\beta_2>0\).  The confirmation window is 9
June--5 July 2026, contains 27 calendar days, excludes the discovery window,
and uses 2,000 calendar-day bootstrap replications with seed 20260829.

The directional result is unambiguous.  For ETH5,
\(\hat\beta_2=-3.653\) bp per unit \(x\), with 95\% interval
\([-4.146,-3.026]\); for BASE5, \(\hat\beta_2=-1.478\) bp per unit \(x\),
with interval \([-1.775,-1.107]\).  In both primary markets, the estimated slope change has the opposite sign
from the frozen positive directional prediction.  The secondary BASE1 estimate is also negative.  The wording of the
main result follows this frozen test rather than the exploratory discovery
shape.

\begin{table}[!t]\centering\small
\caption{Frozen confirmation of the global fixed-$x=1$ hinge}\label{tab:confirmation}
\begin{tabular}{lrrrr}\toprule
Market & $N$ & $\hat\beta_0$ (bp) & $\hat\beta_1$ (bp per $x$) & $\hat\beta_2$ (bp per $x$) [95\% CI] \\ \midrule
ETH5 & 89,577 & -1.428 & 3.608 & -3.653 [-4.146, -3.026] \\
BASE5 & 309,109 & -0.474 & 1.444 & -1.478 [-1.775, -1.107] \\
BASE1 & 490,893 & -0.797 & 1.674 & -1.680 [-1.896, -1.407] \\
\bottomrule\end{tabular}
\parbox{0.95\linewidth}{\footnotesize Notes: Same-block conditional correction among swap blocks, 09 June--05 July 2026, 27 days for each market. Model: $C=\beta_0+\beta_1x+\beta_2(x-1)_++\varepsilon$, where $x$ is dimensionless. After exploratory discovery analysis and before inspecting confirmation outcomes, the breakpoint, positive expected $\beta_2$, and bootstrap protocol were pre-specified and frozen. The confirmation analysis uses 2,000 calendar-day bootstrap replications (seed 20260829). The expected positive sign on $\hat\beta_2$ is not confirmed in any of the three markets (all 95\% CIs lie entirely below zero); the sign is rejected on both primary markets, ETH5 and BASE5, and also on the secondary market, BASE1.}
\end{table}

\begin{figure}[t]
\centering
\includegraphics[width=\linewidth]{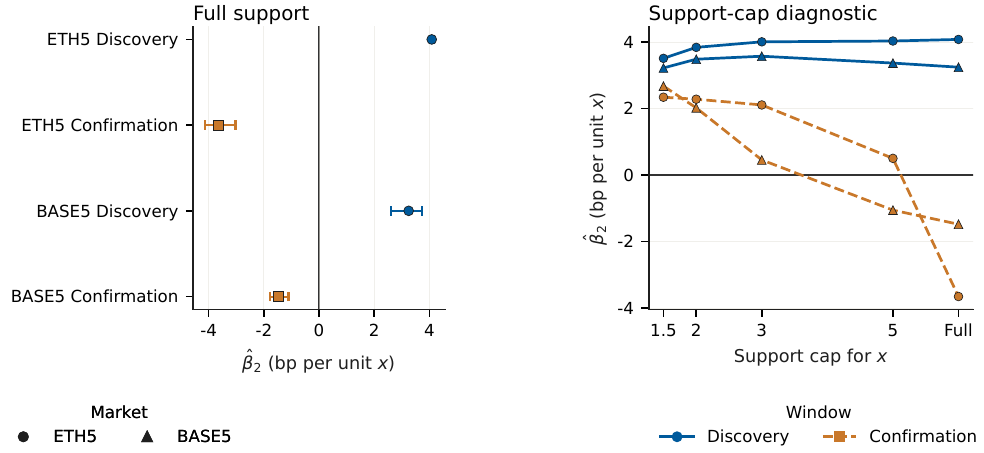}
\caption{Global hinge estimates and post-confirmatory support diagnostic.
Both panels report \(\hat\beta_2\) in basis points per unit \(x\). The left
panel uses the full support; the right panel reports the predetermined cap
ladder. Marker shape encodes market and color/line style encode window.
The diagnostic does not alter the frozen directional result: in both primary
markets the estimated slope change has the opposite sign from the
pre-specified positive prediction.}
\label{fig:support}
\end{figure}

The post-confirmatory support diagnostic qualifies this global failure.
Local windows around \(x=1\) and caps through \(x\leq2\) have positive hinge
estimates in both primary markets and both periods, whereas full-support
estimates reverse. Figure~\ref{fig:support} summarizes the global estimates
and the predetermined support-cap ladder; Supplementary
Appendix~\ref{app:diagnostics} reports the complete fixed ladder in table
form. These descriptive diagnostics establish support sensitivity of the
chosen summary; they do not rescue its frozen directional prediction or
estimate a threshold.

\section{Response-Map Transport Across Windows}
\label{sec:rmt}

Response-map transport (RMT) was designed after observing the frozen
confirmation failure and is post-confirmatory exploratory. It compares
bin-level correction maps across non-overlapping windows. Discovery is
later in calendar time than Confirmation: transporting its map backward
is a retrospective comparison, not a prospective forecast.
For each window and discrepancy bin, we measure its frequency, swap
incidence, and conditional correction magnitude. Their frequency-weighted
product gives aggregate mean correction. Supplementary
Appendix~\ref{app:rmt} gives the exact formulas and bootstrap design.

Applying Discovery's incidence and magnitude maps to Confirmation's state
frequencies overpredicts realized correction. The transport error, defined
as realized minus transported mean correction, is \(-2.212\)\,bp for ETH5
and \(-1.047\)\,bp for BASE5, with both 95\% intervals below zero
(Table~\ref{tab:rmt}). Raw mean correction nevertheless rises slightly.
Giving both maps the same bin weights---the equal-weight average of the
two windows' state frequencies---yields Confirmation-minus-Discovery
differences of \(-1.141\)\,bp and \(-0.525\)\,bp, also with intervals below
zero. Common bins do not equalize within-bin discrepancy distributions.

% Generated from frozen RESPONSE_MAP_TRANSPORT_TABLE.csv; values in bp.
\begin{table}[t]\centering\small
\caption{Post-confirmatory exploratory response-map transport (bp)}\label{tab:rmt}
\begin{tabular}{@{}lrr@{}}\toprule
Quantity & ETH5 & BASE5 \\ \midrule
Raw Discovery mean $\bar C_D$ & $0.484$ & $0.107$ \\
Raw Confirmation mean $\bar C_H$ & $0.580$ & $0.143$ \\
Discovery map on $H$ support $C_{H\leftarrow D}$ & $2.792$ & $1.190$ \\
Transport error $TE_{D\to H}$ & $-2.212\;[-4.559, -0.519]$ & $-1.047\;[-2.600, -0.261]$ \\
\midrule
Standardized Discovery $C_{D,\mathrm{std}}$ & $1.638$ & $0.648$ \\
Standardized Confirmation $C_{H,\mathrm{std}}$ & $0.497$ & $0.124$ \\
Standardized difference $\mathrm{STD\_DIFF}$ & $-1.141\;[-2.328, -0.287]$ & $-0.525\;[-1.308, -0.126]$ \\
\midrule
State composition $\Delta_\pi$ & $+1.256\;[0.457, 2.406]$ & $+0.489\;[0.158, 1.115]$ \\
Execution incidence $\Delta_p$ & $+0.011\;[-0.009, 0.043]$ & $-0.083\;[-0.224, -0.019]$ \\
Conditional magnitude $\Delta_m$ & $-1.171\;[-2.391, -0.280]$ & $-0.370\;[-0.877, -0.088]$ \\
\bottomrule\end{tabular}\par\smallskip
\parbox{0.95\linewidth}{\footnotesize Notes: Designed after the frozen confirmation failure; RMT is post-confirmatory exploratory. $D$: 6 July--5 August 2026; $H$: 9 June--5 July 2026. Common weights are $(\pi_D+\pi_H)/2$. Brackets give 95\% intervals from 2,000 within-window calendar-day bootstrap replicates. Shapley components allocate the change in aggregate mean correction, not $\beta_2$. Adding-up holds before rounding.}
\end{table}

\begin{figure}[t]
\centering
\includegraphics[width=\linewidth]{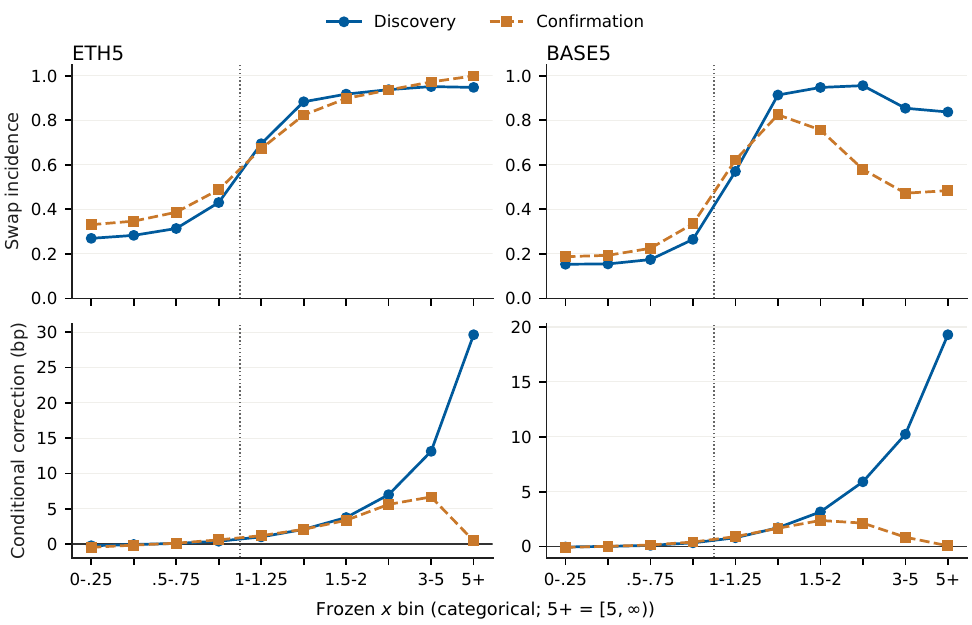}
\caption{Post-confirmatory exploratory response-map transport, designed after
the frozen confirmation failure. Discovery and Confirmation incidence (top)
and conditional correction magnitude (bottom) use the existing fixed bins
for ETH5 and BASE5. All ten frozen bins are retained; some tick labels are
omitted for readability. The \(5+\) label denotes the open-ended
\([5,\infty)\) bin. Horizontal spacing is categorical, and connecting lines
are visual guides only. The dashed line marks the existing \(x=1\)
coordinate, not an estimated breakpoint.}
\label{fig:rmt}
\end{figure}

We use a symmetric Shapley allocation to summarize the contributions of
state composition, execution incidence, and conditional magnitude.
For ETH5, composition contributes \(+1.256\)\,bp and magnitude
\(-1.171\)\,bp, with incidence close to zero. BASE5 has composition
\(+0.489\)\,bp, magnitude \(-0.370\)\,bp and incidence \(-0.083\)\,bp.
These exact allocations concern the change in aggregate mean correction,
not the hinge coefficient or its sign reversal. Positive composition and
negative magnitude contributions offset in both matched 5\,bp pools.
Figure~\ref{fig:rmt} displays the underlying incidence and magnitude maps.

The support-cap robustness exercise was also designed after confirmation
failure. It uses the predeclared ladder \(x\leq1.5,2,3,5\) and Full,
retaining complete fixed bins and renormalizing frequencies within each
window. The qualitative composition-up, magnitude-down pattern persists
after excluding the open-ended \([5,\infty)\) bin in both pools, but is not
established on \(x\leq2\). Full support substantially amplifies the
differences. The complete ladder and pointwise intervals are in
Supplementary Appendix~\ref{app:rmt-support}.
\label{sec:rmt-support}

At \(x\leq5\), ETH5 has transport error \(-0.137\)\,bp, standardized
difference \(-0.095\)\,bp, composition \(+0.217\)\,bp and magnitude
\(-0.085\)\,bp. BASE5 has corresponding estimates of \(-0.210\),
\(-0.106\), \(+0.136\) and \(-0.069\)\,bp. All these intervals exclude
zero in the stated direction. At \(x\leq3\), ETH5 retains the full pattern;
BASE5's standardized-difference and magnitude intervals include zero.
Failure to establish the pattern on \(x\leq2\) is not evidence of
central-map equivalence. No cutoff was searched or threshold estimated.
Because caps renormalize weights, Full-minus-cap differences do not
allocate an additive contribution to the excluded tail.

\section{Discussion}
\label{sec:interpretation}

The central finding is support-dependent transportability across
non-overlapping sample windows. Raw mean correction is slightly higher in
Confirmation, yet its full-support response map yields lower correction
under the common bin weights. The post-confirmatory RMT analysis records offsetting positive composition
and negative conditional-magnitude contributions in both primary 5\,bp
pools. Incidence contributes little to the ETH5 aggregate change and a
smaller negative amount on BASE5. These terms account for the change in
aggregate mean correction in the exact allocation; they do not explain or
decompose \(\beta_2\). The failed frozen directional test and its
support diagnostic retain their separate roles.

The connection to AMM models is deliberately limited.  Li et al.\ calibrate a
fixed-fraction correction-strength object in a stylized price-tracking model
\citep{li2026arbitrage}.  Our conditional mean correction has a related
descriptive role, but it is not an estimate of their structural parameter;
similarly, observed \(P(S=1\mid x)\) is not an estimate of an
arbitrage-arrival probability.  Najnudel et al.\ provide adjacent theoretical
context for fee-mediated AMM price dynamics \citep{najnudel2024arbitrage},
rather than an empirical prediction tested here.  AMM oracle and
state-construction questions have a distinct lineage
\citep{angeris2020improved}.

Several limits are consequential.  The primary strict-prior reference uses only the
specified two direct-USDC venues and requires both to be timely; it is not a
latent efficient price.  Swap occurrence is endogenous.  Same-block
correction measures a native-price change and not realized trading surplus.
The longer AMM-native historical panel improves context but contains no
accepted high-frequency external reference and cannot define \(x\), \(C\),
RMT or the confirmation regression. BASE1 remains secondary.

Transport is assessed on the existing bins, with sparse Discovery tail
observations receiving much greater weight under Confirmation's
composition. Even common-bin standardization leaves within-bin composition
uncontrolled, so a magnitude-map contribution need not represent changed
behavior at the same exact discrepancy, especially in coarse bins. The
qualitative composition-up, magnitude-down result nevertheless survives
removal of the open-ended \([5,\infty)\) bin in both primary pools. The full pattern is not established over \(x\leq2\); broader finite support makes
the differences more visible, and full support strongly amplifies them.
The reported calendar-day bootstrap
preserves within-day dependence but does not establish independence across
days or adjust for choosing RMT after seeing the confirmation failure.
The support-cap intervals are pointwise, without simultaneous coverage
across the nested ladder.
Agreement across the two primary pools is descriptive and may reflect
shared conditions; it is not an independent causal replication.

\section{Conclusion}
\label{sec:conclusion}

Similar aggregate correction can conceal offsetting changes in the states
a market visits and in its conditional price response. In the two primary
5\,bp pools, the composition-up, magnitude-down pattern survives removal of
the open-ended bin, remains unestablished on \(x\leq2\), and is amplified
on full support. The magnitude of these differences depends on the
discrepancy support included. The execution-mediated native-price update
rule of the studied Uniswap v3 pools makes these margins separately
observable. The finding is confined to the observed windows and does not
establish a structural law, universal non-transportability or a
market-efficiency failure.

\clearpage
\appendix
\renewcommand{\thetable}{S\arabic{table}}
\renewcommand{\thefigure}{S\arabic{figure}}
\renewcommand{\theequation}{S\arabic{equation}}
\setcounter{table}{0}
\setcounter{figure}{0}
\setcounter{equation}{0}

\section*{Supplementary Material}
\addcontentsline{toc}{section}{Supplementary Material}
\noindent This supplement retains measurement details, historical context,
full bin-level results and exploratory diagnostics. The frozen directional
test and the exploratory transport analyses have distinct inferential status.

\suppressfloats[t]
\section{Reference Construction and Quality Assurance}
\label{app:reference}

The primary reference (Tier A in the calibration records) uses direct-USDC BBOs from Bybit ETHUSDC and OKX ETH--USDC.  For each block, the implementation selects a quote strictly prior to the block timestamp from each venue, requires both selected quotes to be at most three seconds stale, and computes the equal-weight log midpoint.  It does not substitute a single venue, ETHUSDT, or a USDC--USDT basis proxy when a direct quote is absent.

The Tier-B and Tier-C comparisons in Table~\ref{tab:reference-calibration} are calibration diagnostics only.  Their purpose is to record why the lower-cost constructions are not used to expand the correction panel.  The retained Tier-A row counts and retention rates are reported in Table~\ref{tab:sample-architecture}.

\begin{table}[htbp]\centering\small
\caption{Reference-tier decision}\label{tab:reference-calibration}
\begin{tabular}{lp{5.3cm}l}\toprule
Tier & Construction & Use in this paper \\ \midrule
A & Bybit ETHUSDC + OKX ETH--USDC; strict prior; both $\leq3$s & Benchmark correction sample \\
B & USD proxy plus basis adjustment & Fails calibration; not used \\
C & ETHUSDT plus USDC--USDT basis & Calibration only; not used \\
\bottomrule\end{tabular}
\parbox{0.95\linewidth}{\footnotesize Notes: Full stored calibration metrics are reported in Appendix Table~\ref{tab:reference-calibration-full}. Tier A has no one-venue fallback.}
\end{table}

\begin{center}\tiny
\begin{longtable}{lrrrrrrrrr}
\caption{Full stored reference-tier calibration metrics and agreement semantics}\label{tab:reference-calibration-full}\\
\toprule
Tier & Both retained & MAE & p95 & \shortstack{$x<1$ side\\full overlap} & \shortstack{$x<1$ band-side\\conditional} & \shortstack{Within-$x<1$\\sub-bin aggregate} & \shortstack{$[2,3)$\\bin-side} & \shortstack{$[3,5)$\\bin-side} & \shortstack{$x\geq5$\\bin-side} \\
 & $N$ & (bp) & (bp) & agreement & agreement & agreement & agreement & agreement & agreement \\ \midrule
\endfirsthead
\toprule Tier & Both retained & MAE & p95 & $x<1$ side & $x<1$ conditional & below-one sub-bin & $[2,3)$ & $[3,5)$ & $x\geq5$ \\ \midrule
\endhead
A & -- & 0.00 & 0.00 & 100.0\% & 100.0\% & 100.0\% & 100.0\% & 100.0\% & 100.0\% \\
B & 120,225 & 20.25 & 73.13 & 35.6\% & -- & 5.8\% & 1.5\% & 1.4\% & 0.7\% \\
C & 358,376 & 0.64 & 1.63 & 92.7\% & 90.5\% & 55.9\% & 67.8\% & 81.2\% & 99.3\% \\
\bottomrule
\end{longtable}
\parbox{0.96\linewidth}{\footnotesize Notes: Side agreement compares $\mathbf{1}\{x_{candidate}<1\}$ and $\mathbf{1}\{x_{TierA}<1\}$ over all both-retained rows. The conditional band-side value is the earlier Tier-C stored calculation restricted to rows for which at least one series is below one; it is not the full-overlap side agreement and was not stored for Tier B. The within-$x<1$ sub-bin value is the count-weighted aggregate of the three stored union-based sub-bin records ($[0,.5)$, $[.5,.75)$, $[.75,1)$); it is not an exact mutually exclusive multi-class agreement. Other bin-side columns use the same stored union-based convention. The calibration artifact records both-retained counts but does not separately store a Tier-B/Tier-C freshness rate.}
\end{center}

\section{On-chain Price Reconstruction}
\label{app:reconstruction}

The price panel is reconstructed deterministically from on-chain events.  Pre- and post-state native prices are associated with the same block; the focal-pool swap indicator is computed from that pool's swap events.  A block without a focal-pool swap is retained in the denominator of the extensive margin and has zero correction under the native-price outcome definition.  The reconstruction fixes the price and execution measurements used in the analysis.

The focal pools are ETH5,
\texttt{0x88e6a0c2ddd26feeb64f039a2c41296fcb3f5640} on Ethereum (chain ID 1);
BASE5, \texttt{0xd0b53d9277642d899df5c87a3966a349a798f224} on Base (chain ID
8453); and BASE1, \texttt{0xb4cb800910b228ed3d0834cf79d697127bbb00e5} on Base.
Each pool's identity was verified by direct on-chain calls to the live
contract: ETH5 reports the Uniswap v3 Ethereum factory
\texttt{0x1f98431c8ad98523631ae4a59f267346ea31f984}, and BASE5 and BASE1 report
the Uniswap v3 Base factory
\texttt{0x33128a8fc17869897dce68ed026d694621f6fdfd}.  The fee and tick-spacing
settings returned by the contracts are 500 pips with tick spacing 10 for ETH5
and BASE5, and 100 pips with tick spacing 1 for BASE1, matching the 5\,bp and
1\,bp tiers used throughout.  Discriminating calls for concentrated-liquidity
forks revert on all three pools.  Event ordering and the reconstruction quality
checks follow the procedure described above and in
Appendix~\ref{app:reference}.

\section{Twelve-Second Outcome as a Secondary Appendix}
\label{app:12s}

The primary manuscript uses same-block correction.  A 12-second outcome appeared in the previous theory-note illustration and remains a distinct fixed-time tracking object.  It is not an alias for same-block correction, is not pooled with the primary estimand, and is not used in the confirmation result reported in Table~\ref{tab:confirmation}.

The distinction matters because a fixed-time horizon may span later state changes not attributable to the focal block.  The primary analysis therefore keeps the pre-state, focal swap, and post-state in a single block.  This makes the swap indicator the exact on/off switch in the decomposition; it would not be one for the 12-second object.

\section{Diagnostic Status}
\label{app:diagnostics}

The support caps and symmetric windows in Table~\ref{tab:support} were analyzed only after the primary confirmation test returned the opposite sign.  They use fixed support definitions and are presented to document sensitivity.  They are not discovery-window re-searches, not a new confirmation test, and not evidence for a recovered global result.

After that failure, we evaluated a fixed diagnostic ladder of support caps
and local windows to characterize the result's \emph{support dependence}.
This diagnostic is post-confirmatory: it can explain where the global
summary becomes unstable, but it cannot recover, rescue, or replace the
primary verdict, and it does not identify a new breakpoint or a corrected
confirmatory hypothesis.  The fixed-\(x=1\) hinge is positive in both markets and
both periods in local windows around \(x=1\); capped estimates through
\(x\leq2\) are also positive.  ETH5's capped estimates remain positive through \(x\leq5\); its
full-support estimate differs sharply from them, and the two sets of
estimates differ only in whether the open-ended \([5,\infty)\) bin is
retained.  BASE5's estimate declines as broader support is retained and is
negative over the broader capped and full-support sets.  No breakpoint or
threshold is estimated in either market.  Local/capped behavior and full-support behavior
are different empirical objects: the diagnostic shows where the global
summary fails to transport, not a rescued local law.  These statements
describe the support diagnostic,
not a newly estimated boundary or a universal \(x=1\) rule.

\begin{table}[htbp]\centering\scriptsize
\caption{Post-confirmatory support and local-window diagnostic}\label{tab:support}
\begin{tabular}{llrrrrrrr}\toprule
Market & Period & $x\leq1.5$ & $x\leq2$ & $x\leq3$ & $x\leq5$ & Full & $.5\leq x\leq1.5$ & $.75\leq x\leq1.25$ \\ \midrule
ETH5 & Discovery & 3.513 & 3.843 & 4.010 & 4.034 & 4.082 & 3.020 & 1.719 \\
ETH5 & Confirmation & 2.344 & 2.283 & 2.111 & 0.504 & -3.653 & 1.801 & 1.228 \\
BASE5 & Discovery & 3.224 & 3.487 & 3.577 & 3.371 & 3.247 & 2.625 & 1.668 \\
BASE5 & Confirmation & 2.678 & 2.024 & 0.457 & -1.053 & -1.478 & 1.981 & 1.370 \\
\bottomrule\end{tabular}
\parbox{0.95\linewidth}{\footnotesize Notes: Entries are fixed-$x=1$ hinge slope changes in bp per unit $x$. All predeclared support caps and local windows are reported. This diagnostic was conducted after the frozen confirmation failed; it explains support dependence and does not alter the failed primary directional prediction.}
\end{table}

The corresponding figure appears in the main text as Figure~\ref{fig:support}.

\section{Full Bin-Level Decomposition}
\label{app:decomposition}

\begin{table}[htbp]\centering\scriptsize
\caption{Compact exact-decomposition summary across fixed bins}\label{tab:decomposition}
\begin{tabular}{llrrrrr}\toprule
Market & Window & $N$ & $P(S=1\mid x)$ range & $E[C\mid S=1,x]$ range & $E[C\mid x]$ range & max $|\mathrm{resid.}|$ \\
 & & & & (bp) & (bp) & \\ \midrule
ETH5 & Discovery & 183,993 & 0.270--0.951 & -0.226--29.626 & -0.061--28.067 & 4.34e-19 \\
ETH5 & Confirmation & 170,513 & 0.331--0.999 & -0.447--6.682 & -0.148--6.494 & 1.08e-19 \\
BASE5 & Discovery & 1,112,362 & 0.153--0.955 & -0.040--19.297 & -0.006--16.151 & 2.17e-19 \\
BASE5 & Confirmation & 1,052,212 & 0.187--0.824 & -0.067--2.379 & -0.013--1.800 & 1.69e-21 \\
\bottomrule\end{tabular}
\parbox{0.96\linewidth}{\footnotesize Notes: Ranges cover every fixed bin; Figures~\ref{fig:incidence}--\ref{fig:intensity} plot all bins, and Appendix Table~\ref{tab:decomposition-full} reports the full bin-by-bin table. The residual verifies $\E[C\mid x]=P(S=1\mid x)\E[C\mid S=1,x]$ under same-block measurement.}
\end{table}

\begin{center}\scriptsize
\begin{longtable}{llrrrrrr}
\caption{Exact decomposition by frozen discrepancy bin}\label{tab:decomposition-full}\\
\toprule
Market/window & $x$ bin & $N$ & $P(S\mid x)$ & $E[C\mid S,x]$ (bp) & $E[C\mid x]$ (bp) & Product (bp) & Residual \\ \midrule
\endfirsthead
\multicolumn{8}{@{}l}{\textit{Table~\thetable\ (continued)}}\\[2pt]
\toprule
Market/window & $x$ bin & $N$ & $P(S\mid x)$ & $E[C\mid S,x]$ (bp) & $E[C\mid x]$ (bp) & Product (bp) & Residual \\ \midrule
\endhead
ETH5 Discovery & [0,0.25) & 38,432 & 0.270 & -0.226 & -0.061 & -0.061 & 0.00e+00 \\
 & [0.25,0.5) & 37,720 & 0.283 & -0.049 & -0.014 & -0.014 & 0.00e+00 \\
 & [0.5,0.75) & 36,157 & 0.314 & 0.097 & 0.030 & 0.030 & 0.00e+00 \\
 & [0.75,1.0) & 32,343 & 0.430 & 0.411 & 0.177 & 0.177 & 0.00e+00 \\
 & [1.0,1.25) & 19,602 & 0.694 & 1.024 & 0.711 & 0.711 & 0.00e+00 \\
 & [1.25,1.5) & 9,098 & 0.883 & 2.088 & 1.844 & 1.844 & 0.00e+00 \\
 & [1.5,2.0) & 6,919 & 0.917 & 3.766 & 3.454 & 3.454 & 0.00e+00 \\
 & [2.0,3.0) & 3,016 & 0.937 & 7.002 & 6.564 & 6.564 & 0.00e+00 \\
 & [3.0,5.0) & 592 & 0.951 & 13.128 & 12.485 & 12.485 & 0.00e+00 \\
 & [5.0,inf) & 114 & 0.947 & 29.626 & 28.067 & 28.067 & -4.34e-19 \\
\addlinespace
ETH5 Confirmation & [0,0.25) & 31,207 & 0.331 & -0.447 & -0.148 & -0.148 & 0.00e+00 \\
 & [0.25,0.5) & 30,937 & 0.347 & -0.138 & -0.048 & -0.048 & 8.47e-22 \\
 & [0.5,0.75) & 30,221 & 0.387 & 0.135 & 0.052 & 0.052 & 0.00e+00 \\
 & [0.75,1) & 26,306 & 0.488 & 0.604 & 0.295 & 0.295 & 0.00e+00 \\
 & [1,1.25) & 15,771 & 0.672 & 1.195 & 0.803 & 0.803 & 0.00e+00 \\
 & [1.25,1.5) & 8,393 & 0.823 & 2.099 & 1.728 & 1.728 & 0.00e+00 \\
 & [1.5,2) & 8,069 & 0.898 & 3.377 & 3.031 & 3.031 & 5.42e-20 \\
 & [2,3) & 4,621 & 0.936 & 5.625 & 5.265 & 5.265 & 1.08e-19 \\
 & [3,5) & 2,103 & 0.972 & 6.682 & 6.494 & 6.494 & 1.08e-19 \\
 & [5,inf) & 12,885 & 0.999 & 0.468 & 0.467 & 0.467 & -6.78e-21 \\
\addlinespace
BASE5 Discovery & [0,0.25) & 264,361 & 0.153 & -0.040 & -0.006 & -0.006 & 0.00e+00 \\
 & [0.25,0.5) & 268,626 & 0.155 & 0.018 & 0.003 & 0.003 & 0.00e+00 \\
 & [0.5,0.75) & 265,851 & 0.174 & 0.106 & 0.018 & 0.018 & -2.12e-22 \\
 & [0.75,1.0) & 211,310 & 0.265 & 0.342 & 0.091 & 0.091 & 1.69e-21 \\
 & [1.0,1.25) & 76,855 & 0.570 & 0.805 & 0.459 & 0.459 & 6.78e-21 \\
 & [1.25,1.5) & 16,265 & 0.913 & 1.714 & 1.565 & 1.565 & 2.71e-20 \\
 & [1.5,2.0) & 7,040 & 0.947 & 3.161 & 2.994 & 2.994 & 0.00e+00 \\
 & [2.0,3.0) & 1,613 & 0.955 & 5.902 & 5.638 & 5.638 & 0.00e+00 \\
 & [3.0,5.0) & 349 & 0.854 & 10.230 & 8.735 & 8.735 & 1.08e-19 \\
 & [5.0,inf) & 92 & 0.837 & 19.297 & 16.151 & 16.151 & -2.17e-19 \\
\addlinespace
BASE5 Confirmation & [0,0.25) & 238,171 & 0.187 & -0.067 & -0.013 & -0.013 & 2.12e-22 \\
 & [0.25,0.5) & 234,484 & 0.193 & 0.021 & 0.004 & 0.004 & -5.29e-23 \\
 & [0.5,0.75) & 227,243 & 0.225 & 0.142 & 0.032 & 0.032 & 0.00e+00 \\
 & [0.75,1) & 163,950 & 0.335 & 0.411 & 0.138 & 0.138 & 1.69e-21 \\
 & [1,1.25) & 62,979 & 0.621 & 0.907 & 0.564 & 0.564 & 0.00e+00 \\
 & [1.25,1.5) & 22,479 & 0.824 & 1.669 & 1.376 & 1.376 & 0.00e+00 \\
 & [1.5,2) & 16,890 & 0.756 & 2.379 & 1.800 & 1.800 & 0.00e+00 \\
 & [2,3) & 13,809 & 0.579 & 2.138 & 1.239 & 1.239 & 0.00e+00 \\
 & [3,5) & 16,885 & 0.472 & 0.853 & 0.403 & 0.403 & 0.00e+00 \\
 & [5,inf) & 55,322 & 0.484 & 0.071 & 0.034 & 0.034 & -4.24e-22 \\
\addlinespace
\bottomrule
\end{longtable}
\parbox{0.96\linewidth}{\footnotesize Notes: $C=|\log X^*-\log P^{pre}|-|\log X^*-\log P^{post}|$ is same-block signed correction. $S$ indicates at least one focal-pool swap. The product equals the mean by construction because no focal-pool swap implies $C=0$ exactly. Discovery is exploratory; confirmation rows are a non-overlapping pre-discovery sample.}
\end{center}

\begin{figure}[htbp]
\centering
\includegraphics[width=\linewidth]{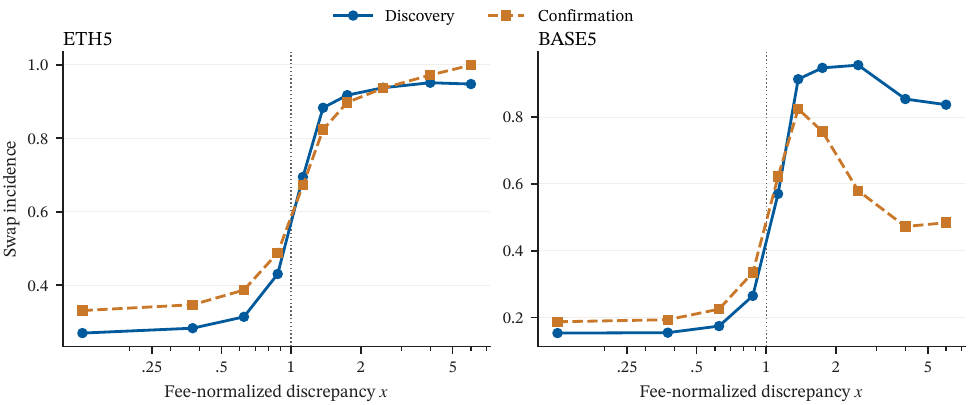}
\caption{Observed focal-pool swap incidence by fixed discrepancy bin.  Discovery is exploratory; confirmation is an earlier, non-overlapping window. Lines connect fixed-bin summaries only.}
\label{fig:incidence}
\end{figure}

\begin{figure}[htbp]
\centering
\includegraphics[width=\linewidth]{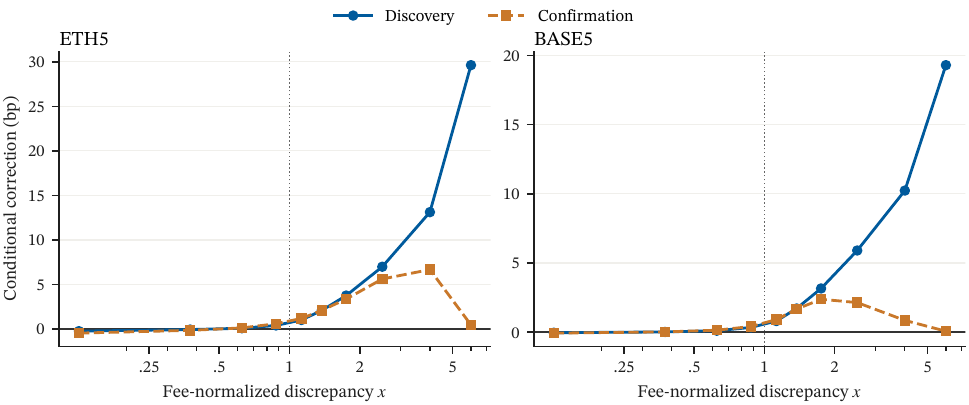}
\caption{Observed same-block correction conditional on a focal-pool swap, by fixed discrepancy bin.  This is the intensive margin of the exact decomposition.}
\label{fig:intensity}
\end{figure}

The separate margin plots in Figures~\ref{fig:incidence} and~\ref{fig:intensity}
retain the bin profiles on a logarithmic horizontal display; the combined
response maps appear in Figure~\ref{fig:rmt} in the main text.

\section{Historical Context and Scope}
\label{app:history}

The high-frequency correction variables require the primary strict-prior BBO reference and are therefore limited to 57 days.  A separate AMM-native panel provides context over the available histories: event reconstruction begins on 5 May 2021 for ETH5, 6 September 2023 for BASE5, and 16 September 2023 for BASE1; the daily series used in Table~\ref{tab:historical-context} starts on the following full UTC day.  This panel contains no external reference, \(x\), or \(C\).

For each pool, the table places the high-frequency window's mean daily
AMM-native observable in its own full-history distribution.  The labels are
descriptive, not estimated regimes: broadly typical means that all six
substantive metrics lie between the 10th and 90th percentiles, while mixed
regime records at least one substantive tail value.  ETH5 and BASE5 meet the
former description.  BASE1 is mixed because its Mint/Burn count is at the
98.3rd percentile.  We exclude median seconds between swaps and pool age
because they are structural timestamp or end-of-sample artifacts, not
comparable behavioral context metrics.

\begin{table}[htbp]\centering\scriptsize
\caption{Historical position of the high-frequency window}\label{tab:historical-context}
\begin{tabular}{lrrrrrrl}\toprule
Pool & Swap-block & Swap count & Volume proxy & Liquidity & Mint/Burn & 1h RV & Classification \\
 & percentile & percentile & percentile & percentile & percentile & percentile & \\ \midrule
ETH5 & 27.5 & 41.2 & 21.3 & 26.2 & 38.3 & 37.6 & Broadly typical \\
BASE5 & 31.1 & 42.1 & 34.2 & 28.4 & 27.1 & 32.2 & Broadly typical \\
BASE1 & 45.7 & 58.1 & 62.0 & 63.7 & 98.3 & 26.8 & Mixed regime \\
\bottomrule\end{tabular}
\parbox{0.95\linewidth}{\footnotesize Notes: Percentiles place the 57-day window's mean daily AMM-native observable in the pool's own full-history daily distribution. No external reference is used; $x$ and $C$ are not defined here. Median seconds-between-swaps and pool age are excluded because they are structural timestamp/end-of-sample artifacts.}
\end{table}

\begin{figure}[htbp]
\centering
\includegraphics[width=\linewidth]{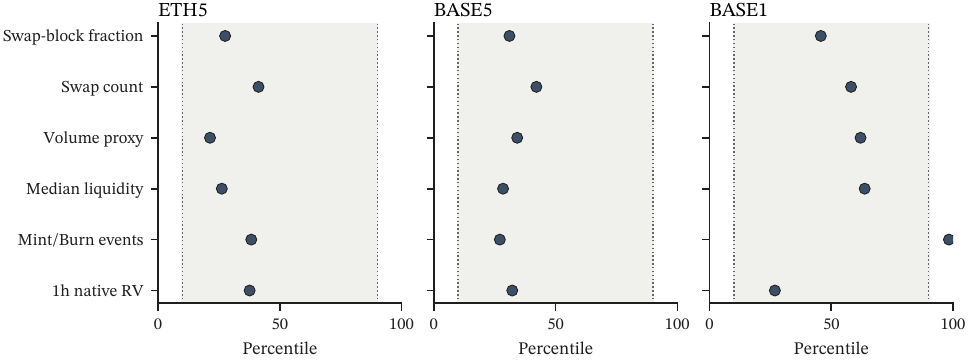}
\caption{AMM-native historical context. Points locate the high-frequency window's mean daily AMM-native observables within each pool's own history; the shaded band is the descriptive 10th--90th-percentile range. These series do not use an external reference and do not define correction variables.}
\label{fig:history}
\end{figure}

\section{Response-Map Transport Methods}
\label{app:rmt}

RMT was designed after the frozen confirmation result and is
post-confirmatory exploratory. Discovery \(D\) covers 6 July--5 August 2026;
Confirmation \(H\) covers 9 June--5 July 2026. The labels describe analysis
roles rather than calendar order. Retain the existing high-frequency
eligibility filter and finite \(x,C\), including non-swap blocks with
\(C=0\). The primary-market counts and bin summaries are those in
Table~\ref{tab:decomposition-full}: Discovery has 30 represented UTC days
and Confirmation 27. No BASE1 RMT is included.

For each primary market, let \(D\) denote Discovery and \(H\) Confirmation.
The labels refer to analytical roles: Confirmation is the earlier calendar
window, so \(D\to H\) is a retrospective transport exercise, not a
prospective forecast. Using the existing fixed discrepancy bins \(b\), define
\[
 \pi_w(b)=P_w(x\in b),\qquad
 p_w(b)=P_w(S=1\mid x\in b),\qquad
 m_w(b)=\E_w[C\mid S=1,x\in b].
\]
Writing \(\bar C_w=\E_w[C]\), the accounting identity gives
\(\bar C_w=\sum_b\pi_w(b)p_w(b)m_w(b)\). The Discovery response map applied
to Confirmation's state composition is
\begin{equation}
 C_{H\leftarrow D}=\sum_b\pi_H(b)p_D(b)m_D(b),\qquad
 TE_{D\to H}=\bar C_H-C_{H\leftarrow D}.
 \label{eq:rmt-transport}
\end{equation}

Use the same bin weights for both response maps,
\(\bar\pi(b)=\tfrac12[\pi_D(b)+\pi_H(b)]\), and define
\begin{equation}
 \begin{aligned}
 C_{D,\mathrm{std}}&=\sum_b\bar\pi(b)p_D(b)m_D(b),&
 C_{H,\mathrm{std}}&=\sum_b\bar\pi(b)p_H(b)m_H(b),\\
 \mathrm{STD\_DIFF}&=C_{H,\mathrm{std}}-C_{D,\mathrm{std}}.
 \end{aligned}
 \label{eq:rmt-standardization}
\end{equation}

We use a symmetric Shapley allocation to summarize the contributions of
state composition, execution incidence, and conditional magnitude.
Let \(F(\pi,p,m)=\sum_b\pi(b)p(b)m(b)\). Averaging marginal changes over
all six orders of replacing Discovery factors by Confirmation factors gives
\begin{equation}
 \Delta=F(\pi_H,p_H,m_H)-F(\pi_D,p_D,m_D)
       =\Delta_\pi+\Delta_p+\Delta_m.
 \label{eq:rmt-shapley}
\end{equation}
The components allocate changes in mean correction to state composition,
the execution-incidence map, and the conditional-magnitude map, respectively.
The allocation includes interactions through the six-order average.

The frozen bins are
\[
 \begin{gathered}
 [0,.25),\ [.25,.5),\ [.5,.75),\ [.75,1),\ [1,1.25),\\
 [1.25,1.5),\ [1.5,2),\ [2,3),\ [3,5),\ [5,\infty).
 \end{gathered}
\]
For retained counts \(n_w(b)\), swap counts \(n_{S,w}(b)\), and summed
swap-block correction \(c_w(b)\), estimate
\[
 \widehat\pi_w(b)=\frac{n_w(b)}{\sum_jn_w(j)},\qquad
 \widehat p_w(b)=\frac{n_{S,w}(b)}{n_w(b)},\qquad
 \widehat m_w(b)=\frac{c_w(b)}{n_{S,w}(b)}.
\]
Equations~\eqref{eq:rmt-transport}--\eqref{eq:rmt-shapley} use these estimates
and all bins, without trimming. The common weights
\(\bar\pi=(\pi_D+\pi_H)/2\) give equal weight to windows, not to pooled
sample sizes.

For completeness, let \(v(A)\) be \(F\) with factors in
\(A\subseteq\{\pi,p,m\}\) taken from \(H\) and the others from \(D\).
For each factor \(j\), the exact six-permutation Shapley allocation is
\[
 \Delta_j=\frac{1}{6}\sum_{\sigma\in\mathcal S_3}
 \left[v\bigl(A_\sigma(j)\cup\{j\}\bigr)-v\bigl(A_\sigma(j)\bigr)\right],
\]
where \(A_\sigma(j)\) contains the factors preceding \(j\) in order
\(\sigma\). The components sum to \(\bar C_H-\bar C_D\) before rounding;
they do not allocate the hinge slope change \(\beta_2\).

The reported 95\% intervals are percentile intervals from 2,000 bootstrap
replicates (seed 20260907), resampling UTC calendar days with replacement
separately within each window and retaining all observations in each sampled
day. Bin frequencies and both maps are recomputed jointly in every
replicate. A replicate with an undefined required bin mean is invalid for
the corresponding statistic; there is no zero-filling, borrowing or merging.
All reported headline statistics have 2,000 valid replicates in both markets.
These intervals describe the exploratory analysis and are not adjusted for
its post-confirmatory selection.

Secondary omnibus diagnostics compare the full incidence or magnitude
vectors across bins using a Moore--Penrose Wald statistic and centered
bootstrap draws. They do not drive the transport conclusion. The
intensive-margin covariance matrices have full rank (10) but condition
numbers of approximately \(2.0\times10^4\) for ETH5 and
\(2.3\times10^6\) for BASE5. This numerical conditioning limits the
interpretation of the omnibus tests; the main evidence is the transport,
standardization and component intervals in Table~\ref{tab:rmt}.

\section{Support-Cap Robustness}
\label{app:rmt-support}

This post-confirmatory exploratory robustness uses the existing cap ladder
\(x\leq1.5,2,3,5\) and Full, retaining respectively the first 6, 7, 8, 9
and all 10 frozen bins in Appendix~\ref{app:rmt}. Complete half-open bins
are used: the finite retained sets are \([0,c)\). No retained observation
is exactly at a finite cap, so these sets coincide with the stated
\(x\leq c\) labels for this sample and its resamples.

For each window and cap, set
\[
 \pi_{w,c}(b)=\frac{n_w(b)}{\sum_{j\text{ retained}}n_w(j)}.
\]
The within-bin incidence and magnitude maps are unchanged by restriction.
Equations~\eqref{eq:rmt-transport}--\eqref{eq:rmt-shapley} then apply over
the retained bins with these normalized frequencies and common weights
\((\pi_{D,c}+\pi_{H,c})/2\). Thus the capped mean is
\(\bar C_{w,c}=\sum_b\pi_{w,c}(b)p_w(b)m_w(b)\), and its exact Shapley
allocation remains a decomposition of a mean change, not the hinge result.
Different caps condition on different samples; Full-minus-cap differences
are not an additive tail decomposition.

\begin{figure}[p]
\centering
\includegraphics[width=\linewidth]{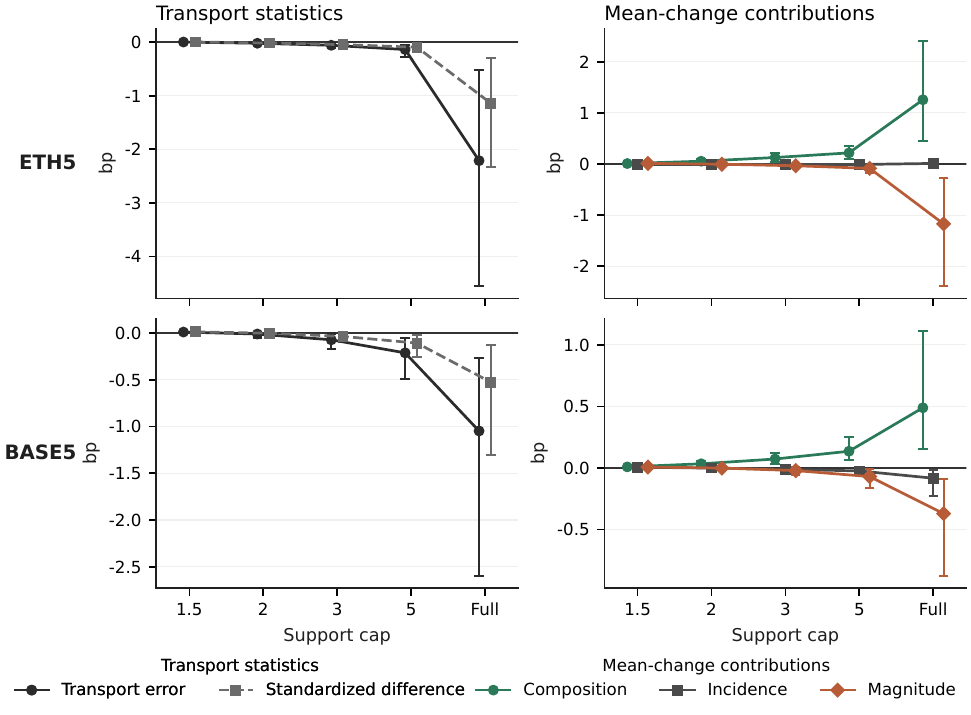}
\caption{Post-confirmatory exploratory robustness across predeclared support
caps. Left panels report transport error and standardized difference; right
panels report mean-change contributions (Composition, Incidence, Magnitude)
from the symmetric Shapley allocation of the change in aggregate mean
correction. Lines only connect the predeclared cap points; there is no
cutoff search, smoothing or threshold estimation. Intervals are pointwise
95\% calendar-day bootstrap intervals. Full-support magnitude is strongly
amplified with inclusion of the open-ended tail. The qualitative
composition-up, magnitude-down pattern persists before that bin in both
primary markets, though it is not established on \(x\leq2\). Each cap
renormalizes its weights. Horizontal spacing is categorical; small component
offsets separate intervals. Panels use separate labeled linear scales.}
\label{fig:rmt-support}
\end{figure}

The bootstrap retains the original window-specific UTC-day universes and
uses the same 2,000 resamples (seed 20260907) across caps. All maps and cap
frequencies are recomputed within each replicate. A retained bin with
undefined incidence or magnitude invalidates that cap's required
statistics, without filling or merging; excluded bins do not invalidate a
cap. All headline market/cap/statistic combinations have 2,000 valid
replicates and zero invalid share. Table~\ref{tab:rmt-support} reports the
full ladder; Figure~\ref{fig:rmt-support} shows its support dependence.
The intervals are pointwise and do not adjust for selecting the analysis
after confirmation failure. They do not provide simultaneous coverage
across caps, and crossing zero does not establish equivalence.

\begin{table}[p]\centering\small
\caption{Post-confirmatory exploratory support-cap robustness}\label{tab:rmt-support}
\textit{Panel A: retained counts and capped means (bp)}\par\smallskip
\begin{tabular}{@{}llrrrr@{}}\toprule
Market & Cap & $N_D$ & $N_H$ & $\bar C_{D,c}$ & $\bar C_{H,c}$ \\ \midrule
ETH5 & $x\leq1.5$ & 173,352 & 142,835 & 0.20003 & 0.21285 \\
ETH5 & $x\leq2$ & 180,271 & 150,904 & 0.32493 & 0.36354 \\
ETH5 & $x\leq3$ & 183,287 & 155,525 & 0.42759 & 0.50917 \\
ETH5 & $x\leq5$ & 183,879 & 157,628 & 0.46641 & 0.58902 \\
ETH5 & Full & 183,993 & 170,513 & 0.48351 & 0.57982 \\
BASE5 & $x\leq1.5$ & 1,103,268 & 949,306 & 0.07603 & 0.09926 \\
BASE5 & $x\leq2$ & 1,110,308 & 966,196 & 0.09453 & 0.12899 \\
BASE5 & $x\leq3$ & 1,111,921 & 980,005 & 0.10257 & 0.14463 \\
BASE5 & $x\leq5$ & 1,112,270 & 996,890 & 0.10528 & 0.14900 \\
BASE5 & Full & 1,112,362 & 1,052,212 & 0.10661 & 0.14297 \\
\bottomrule\end{tabular}\par\medskip
\textit{Panel B: transport and mean-change allocation (bp)}\par\smallskip
\setlength{\tabcolsep}{3pt}
\begin{tabular}{@{}lrrrrr@{}}\toprule
Cap & $TE_c$ & $\mathrm{STD\_DIFF}_c$ & $\Delta_{\pi,c}$ & $\Delta_{p,c}$ & $\Delta_{m,c}$ \\ \midrule
\multicolumn{6}{l}{\textit{ETH5}} \\
$x\leq1.5$ & \shortstack{$+0.00327$\\{\scriptsize$[-0.01765, 0.02351]$}} & \shortstack{$+0.00370$\\{\scriptsize$[-0.01728, 0.02402]$}} & \shortstack{$+0.00911$\\{\scriptsize$[-0.01306, 0.03177]$}} & \shortstack{$-0.00834$\\{\scriptsize$[-0.01405, -0.00179]$}} & \shortstack{$+0.01205$\\{\scriptsize$[-0.00581, 0.02851]$}} \\[4pt]
$x\leq2$ & \shortstack{$-0.01955$\\{\scriptsize$[-0.05060, 0.00803]$}} & \shortstack{$-0.01591$\\{\scriptsize$[-0.04552, 0.01015]$}} & \shortstack{$+0.05448$\\{\scriptsize$[0.00266, 0.10595]$}} & \shortstack{$-0.01115$\\{\scriptsize$[-0.01796, -0.00334]$}} & \shortstack{$-0.00473$\\{\scriptsize$[-0.03276, 0.01751]$}} \\[4pt]
$x\leq3$ & \shortstack{$-0.05755$\\{\scriptsize$[-0.11321, -0.01671]$}} & \shortstack{$-0.04549$\\{\scriptsize$[-0.09156, -0.00997]$}} & \shortstack{$+0.12703$\\{\scriptsize$[0.03736, 0.21564]$}} & \shortstack{$-0.01109$\\{\scriptsize$[-0.01871, -0.00263]$}} & \shortstack{$-0.03437$\\{\scriptsize$[-0.08208, -0.00102]$}} \\[4pt]
$x\leq5$ & \shortstack{$-0.13671$\\{\scriptsize$[-0.28377, -0.04822]$}} & \shortstack{$-0.09466$\\{\scriptsize$[-0.18699, -0.03042]$}} & \shortstack{$+0.21746$\\{\scriptsize$[0.09923, 0.34369]$}} & \shortstack{$-0.00939$\\{\scriptsize$[-0.01776, -0.00023]$}} & \shortstack{$-0.08547$\\{\scriptsize$[-0.18161, -0.02093]$}} \\[4pt]
Full & \shortstack{$-2.21198$\\{\scriptsize$[-4.55869, -0.51885]$}} & \shortstack{$-1.14083$\\{\scriptsize$[-2.32839, -0.28676]$}} & \shortstack{$+1.25606$\\{\scriptsize$[0.45739, 2.40648]$}} & \shortstack{$+0.01113$\\{\scriptsize$[-0.00936, 0.04342]$}} & \shortstack{$-1.17089$\\{\scriptsize$[-2.39130, -0.28048]$}} \\[4pt]
\midrule
\multicolumn{6}{l}{\textit{BASE5}} \\
$x\leq1.5$ & \shortstack{$+0.01256$\\{\scriptsize$[-0.00390, 0.02622]$}} & \shortstack{$+0.01407$\\{\scriptsize$[-0.00155, 0.02759]$}} & \shortstack{$+0.00918$\\{\scriptsize$[-0.00179, 0.02121]$}} & \shortstack{$+0.00614$\\{\scriptsize$[0.00020, 0.01166]$}} & \shortstack{$+0.00791$\\{\scriptsize$[-0.00320, 0.01751]$}} \\[4pt]
$x\leq2$ & \shortstack{$-0.00854$\\{\scriptsize$[-0.04549, 0.01655]$}} & \shortstack{$-0.00031$\\{\scriptsize$[-0.02746, 0.02005]$}} & \shortstack{$+0.03451$\\{\scriptsize$[0.01349, 0.05810]$}} & \shortstack{$-0.00008$\\{\scriptsize$[-0.00931, 0.00812]$}} & \shortstack{$+0.00003$\\{\scriptsize$[-0.01827, 0.01305]$}} \\[4pt]
$x\leq3$ & \shortstack{$-0.07041$\\{\scriptsize$[-0.17318, -0.00311]$}} & \shortstack{$-0.03445$\\{\scriptsize$[-0.09355, 0.00660]$}} & \shortstack{$+0.07327$\\{\scriptsize$[0.03574, 0.12100]$}} & \shortstack{$-0.01032$\\{\scriptsize$[-0.02545, 0.00260]$}} & \shortstack{$-0.02090$\\{\scriptsize$[-0.05960, 0.00494]$}} \\[4pt]
$x\leq5$ & \shortstack{$-0.21035$\\{\scriptsize$[-0.48694, -0.04679]$}} & \shortstack{$-0.10572$\\{\scriptsize$[-0.24976, -0.01690]$}} & \shortstack{$+0.13637$\\{\scriptsize$[0.06257, 0.24964]$}} & \shortstack{$-0.02342$\\{\scriptsize$[-0.05215, -0.00306]$}} & \shortstack{$-0.06923$\\{\scriptsize$[-0.16336, -0.01065]$}} \\[4pt]
Full & \shortstack{$-1.04663$\\{\scriptsize$[-2.59992, -0.26118]$}} & \shortstack{$-0.52453$\\{\scriptsize$[-1.30778, -0.12596]$}} & \shortstack{$+0.48914$\\{\scriptsize$[0.15795, 1.11506]$}} & \shortstack{$-0.08253$\\{\scriptsize$[-0.22426, -0.01874]$}} & \shortstack{$-0.37025$\\{\scriptsize$[-0.87652, -0.08841]$}} \\[4pt]
\bottomrule\end{tabular}\par\smallskip
\parbox{0.97\linewidth}{\footnotesize Notes: Brackets are pointwise 95\% percentile intervals from 2,000 within-window calendar-day bootstrap replicates, seed 20260907. Every market/cap/statistic has 2,000 valid replicates and 0\% invalid share. Complete frozen bins are retained; no observations equal the finite cap boundaries. State frequencies are renormalized within each window and cap. Full reproduces Table~\ref{tab:rmt} before rounding. Shapley components allocate capped aggregate mean changes, not $\beta_2$. Neither simultaneous nor post-selection coverage is asserted.}
\end{table}

\clearpage
\section*{Declaration of generative AI and AI-assisted technologies in the writing process}

During the preparation of this work, the author used Claude Code to assist with manuscript
organization, language editing, LaTeX preparation, code-level formatting of data
visualizations, and submission-compliance checks. Empirical results and specifications were
produced by author-controlled code, and all figures were rendered deterministically from
frozen numerical inputs using author-reviewed Matplotlib scripts; no generative image model
was used.
After using this service, the author reviewed and edited the content as needed and takes full
responsibility for the content of the article.

\clearpage
\bibliographystyle{plainnat}
\bibliography{references}

\begin{thebibliography}{15}
\providecommand{\natexlab}[1]{#1}
\providecommand{\url}[1]{\texttt{#1}}
\expandafter\ifx\csname urlstyle\endcsname\relax
  \providecommand{\doi}[1]{doi: #1}\else
  \providecommand{\doi}{doi: \begingroup \urlstyle{rm}\Url}\fi

\bibitem[Amihud(2002)]{amihud2002illiquidity}
Yakov Amihud.
\newblock Illiquidity and stock returns: Cross-section and time-series effects.
\newblock \emph{Journal of Financial Markets}, 5\penalty0 (1):\penalty0 31--56,
  2002.
\newblock \doi{10.1016/S1386-4181(01)00024-6}.

\bibitem[Angeris and Chitra(2020)]{angeris2020improved}
Guillermo Angeris and Tarun Chitra.
\newblock Improved price oracles: Constant function market makers.
\newblock In \emph{Proceedings of the 2nd ACM Conference on Advances in
  Financial Technologies}, pages 80--91, 2020.
\newblock \doi{10.1145/3419614.3423251}.
\newblock Also arXiv:2003.10001.

\bibitem[Aoyagi and Ito(2025)]{aoyagi2025coexisting}
Jun Aoyagi and Yuki Ito.
\newblock Coexisting exchange platforms: Limit order books and automated market
  makers.
\newblock \emph{Journal of Political Economy Microeconomics}, 3\penalty0
  (3):\penalty0 611--648, 2025.
\newblock \doi{10.1086/732831}.

\bibitem[Brauneis et~al.(2022{\natexlab{a}})Brauneis, Mestel, Riordan, and
  Theissen]{brauneis2022fees}
Alexander Brauneis, Roland Mestel, Ryan Riordan, and Erik Theissen.
\newblock The anatomy of a fee change---evidence from cryptocurrency markets.
\newblock \emph{Journal of Empirical Finance}, 67:\penalty0 152--167,
  2022{\natexlab{a}}.
\newblock \doi{10.1016/j.jempfin.2022.03.003}.

\bibitem[Brauneis et~al.(2022{\natexlab{b}})Brauneis, Mestel, Riordan, and
  Theissen]{brauneis2022unchained}
Alexander Brauneis, Roland Mestel, Ryan Riordan, and Erik Theissen.
\newblock Bitcoin unchained: Determinants of cryptocurrency exchange liquidity.
\newblock \emph{Journal of Empirical Finance}, 69:\penalty0 106--122,
  2022{\natexlab{b}}.
\newblock \doi{10.1016/j.jempfin.2022.08.004}.

\bibitem[Capponi and Jia(2025)]{capponi2025liquidity}
Agostino Capponi and Ruizhe Jia.
\newblock Liquidity provision on blockchain-based decentralized exchanges.
\newblock \emph{The Review of Financial Studies}, 38\penalty0 (10):\penalty0
  3040--3085, 2025.
\newblock \doi{10.1093/rfs/hhaf046}.

\bibitem[Easley et~al.(2026)Easley, O'Hara, Yang, and
  Zhang]{easley2026microstructure}
David Easley, Maureen O'Hara, Songshan Yang, and Zhibai Zhang.
\newblock Microstructure and market dynamics in crypto markets.
\newblock \emph{Journal of Financial Markets}, page 101071, 2026.
\newblock \doi{10.1016/j.finmar.2026.101071}.

\bibitem[Foucault et~al.(2017)Foucault, Kozhan, and Tham]{foucault2017toxic}
Thierry Foucault, Roman Kozhan, and Wing~Wah Tham.
\newblock Toxic arbitrage.
\newblock \emph{The Review of Financial Studies}, 30\penalty0 (4):\penalty0
  1053--1094, 2017.
\newblock \doi{10.1093/rfs/hhw103}.

\bibitem[Hasbrouck(1991)]{hasbrouck1991information}
Joel Hasbrouck.
\newblock Measuring the information content of stock trades.
\newblock \emph{The Journal of Finance}, 46\penalty0 (1):\penalty0 179--207,
  1991.
\newblock \doi{10.1111/j.1540-6261.1991.tb03749.x}.

\bibitem[Lehar and Parlour(2025)]{lehar2025decentralized}
Alfred Lehar and Christine~A. Parlour.
\newblock Decentralized exchange: The uniswap automated market maker.
\newblock \emph{The Journal of Finance}, 80\penalty0 (1):\penalty0 321--374,
  2025.
\newblock \doi{10.1111/jofi.13405}.

\bibitem[Li et~al.(2026)Li, Dahmani, and Cai]{li2026arbitrage}
Peihao Li, Nadia Dahmani, and Wenqi Cai.
\newblock Arbitrage and the stability of {AMM} price tracking.
\newblock arXiv:2605.06060 [cs.CE], 2026.

\bibitem[Makarov and Schoar(2020)]{makarov2020trading}
Igor Makarov and Antoinette Schoar.
\newblock Trading and arbitrage in cryptocurrency markets.
\newblock \emph{Journal of Financial Economics}, 135\penalty0 (2):\penalty0
  293--319, 2020.
\newblock \doi{10.1016/j.jfineco.2019.07.001}.

\bibitem[Milionis et~al.(2023)Milionis, Moallemi, and
  Roughgarden]{milionis2023automated}
Jason Milionis, Ciamac~C. Moallemi, and Tim Roughgarden.
\newblock Automated market making and arbitrage profits in the presence of
  fees.
\newblock arXiv:2305.14604 [q-fin.MF], 2023.
\newblock Current version July 23, 2025.

\bibitem[Najnudel et~al.(2024)Najnudel, Tung, Yamazaki, and
  Yen]{najnudel2024arbitrage}
Joseph Najnudel, Shen-Ning Tung, Kazutoshi Yamazaki, and Ju-Yi Yen.
\newblock An arbitrage driven price dynamics of automated market makers in the
  presence of fees.
\newblock \emph{Frontiers of Mathematical Finance}, 3\penalty0 (4):\penalty0
  560--571, 2024.
\newblock \doi{10.3934/fmf.2024018}.

\bibitem[Shen et~al.(2025)Shen, Zhang, and Zivot]{shen2025leadership}
Shulin Shen, Yixuan Zhang, and Eric Zivot.
\newblock Improving information leadership share for measuring price discovery.
\newblock \emph{Journal of Empirical Finance}, 83:\penalty0 101638, 2025.
\newblock \doi{10.1016/j.jempfin.2025.101638}.

\end{thebibliography}

\end{document}